\documentclass[conference]{IEEEtran}
\IEEEoverridecommandlockouts

\usepackage{cite}
\usepackage{amsmath,amssymb,amsfonts}
\usepackage{graphicx}
\usepackage{textcomp}
\usepackage{xcolor}
\usepackage{booktabs}
\usepackage{url}
\usepackage{algorithm}
\usepackage{algorithmic}

\usepackage{tikz}
\usetikzlibrary{positioning,arrows.meta,fit,calc,backgrounds}
\definecolor{ovMatFill}{HTML}{EDF4FB}
\definecolor{ovMatGroup}{HTML}{D3E4F3}
\definecolor{ovMatLine}{HTML}{1A5283}
\definecolor{ovMacFill}{HTML}{FEF4E6}
\definecolor{ovMacGroup}{HTML}{FBE3C4}
\definecolor{ovMacLine}{HTML}{9E4D08}
\definecolor{ovModFill}{HTML}{DDF1E8}
\definecolor{ovModLine}{HTML}{136B51}
\definecolor{ovDSE}{HTML}{9C2A6E}

\newcommand{\tablestyle}{\footnotesize\setlength{\tabcolsep}{2pt}\renewcommand{\arraystretch}{1.0}}

\providecommand{\Description}[2][]{}

\def\BibTeX{{\rm B\kern-.05em{\sc i\kern-.025em b}\kern-.08em
    T\kern-.1667em\lower.7ex\hbox{E}\kern-.125emX}}

\makeatletter
\newcommand{\linebreakand}{%
  \end{@IEEEauthorhalign}
  \hfill\mbox{}\par
  \mbox{}\hfill\begin{@IEEEauthorhalign}
}
\makeatother

\begin{document}

\title{Cache-Aware Performance Prediction for Sparse Matrix-Vector Multiplication}

\author{\IEEEauthorblockN{Omid Asudeh}
\IEEEauthorblockA{\textit{University of Utah}\\
Salt Lake City, UT, USA \\
asudeh@cs.utah.edu}
\and
\IEEEauthorblockN{Sina Mahdipour Saravani}
\IEEEauthorblockA{\textit{University of Utah}\\
Salt Lake City, UT, USA \\
sina@cs.utah.edu}
\and
\IEEEauthorblockN{Amir Mohammad Tavakkoli}
\IEEEauthorblockA{\textit{University of Utah}\\
Salt Lake City, UT, USA \\
amir.tavakkoli@utah.edu}
\linebreakand 
\IEEEauthorblockN{Fabrice Rastello}
\IEEEauthorblockA{\textit{Inria}\\
Grenoble, France \\
fabrice.rastello@inria.fr}
\and
\IEEEauthorblockN{Gerald Sabin}
\IEEEauthorblockA{\textit{RNET Technologies}\\
Dayton, OH, USA \\
gsabin@rnet.com}
\and
\IEEEauthorblockN{P. Sadayappan}
\IEEEauthorblockA{\textit{University of Utah}\\
Salt Lake City, UT, USA \\
saday@cs.utah.edu}
}

\maketitle

\begin{abstract}
Performance modeling to predict the execution time of sparse computations on a given platform is very challenging. Sparse matrix-vector multiplication (SpMV) is a critical computing kernel whose performance is very hard to model, due to the irregular data access pattern that depends on the pattern of non-zero elements of the sparse matrix. Since SpMV is a frequently used kernel in scientific computing, effective performance modeling to predict the execution time for SpMV can be very valuable in situations where direct execution is expensive or infeasible, e.g., workload-driven simulation with cycle-accurate simulators during design-space exploration for processor parameters (e.g., for choice of architectural parameters like cache size/associativity). In this paper, we develop an analytical modeling approach to model SpMV execution time as the sum of component costs for computation and data movement through the memory hierarchy. We develop an approach to modeling cache misses during SpMV execution for set-associative caches by adapting classical reuse-distance analysis for modeling misses in a fully associative cache. Model parameters are determined via measurements using synthetic matrices of a range of sizes and a short measurement of the streaming bandwidth. We show that this new approach to analytical modeling for SpMV achieves better accuracy than prior approaches based on feature-based ML models and on cache simulation. We also present a case study that demonstrates the utility of the model in an architecture design-space exploration context.
\end{abstract}


\section{Introduction}
\label{sec:intro}
Performance modeling to predict the execution time of computations on a given platform is very challenging, especially for sparse computations.
Consider the pseudocode in Alg.~\ref{alg:spmv} for Sparse Matrix-Vector Multiplication (SpMV) for a compressed sparse-row (CSR) representation of the sparse matrix.

\begin{algorithm}[t]
\footnotesize
\caption{SpMV in CSR format: $y = Ax$.}
\label{alg:spmv}
\begin{algorithmic}[1]
\REQUIRE \texttt{rowptr}, \texttt{colind}, \texttt{values}, $x$
\ENSURE $y$
\FOR{$i = 0$ to $m - 1$}
    \STATE $\text{sum} \leftarrow 0$
    \FOR{$j = \texttt{rowptr}[i]$ to $\texttt{rowptr}[i+1] - 1$}
        \STATE $\text{sum} \leftarrow \text{sum} + \texttt{values}[j] \cdot x[\,\texttt{colind}[j]\,]$ \COMMENT{irregular access via \texttt{colind[j]}}
    \ENDFOR
    \STATE $y[i] \leftarrow \text{sum}$
\ENDFOR
\end{algorithmic}
\end{algorithm}

When the matrix and vector are larger than cache capacity, the execution time is dominated by data movement costs through the memory hierarchy, which depends on whether accessed data elements are found in the L1/L2/L3 cache or in main memory. Further, the data access pattern is very irregular
due to the indirect vector indexing ($x[\mathrm{col}[j]]$), where the memory access pattern depends heavily on the locations of the non-zero elements of the sparse matrix. 
If we consider the set of sparse matrices in the SuiteSparse collection~\cite{davis2011university}, SpMV throughput varies by more than an order of magnitude across them, driven largely by the difference in cache miss rates.

Since SpMV is a frequently used kernel in scientific computing, effective performance modeling to predict the execution time for SpMV can be very valuable in  situations where direct execution is expensive or infeasible. Workload-driven design-space exploration (e.g., for choice of architectural parameters like cache size/associativity) through detailed simulation is long-standing industrial practice, used by vendors to study
design alternatives long before building them~\cite{emer2002asim}. Cycle-accurate simulation typically runs four to five orders of magnitude slower than native execution~\cite{wunderlich2003smarts,sanchez2013zsim}. A sufficiently accurate performance model can enable assessment of the impact of design choices on large workloads without needing expensive cycle-accurate simulation across the entire workloads.

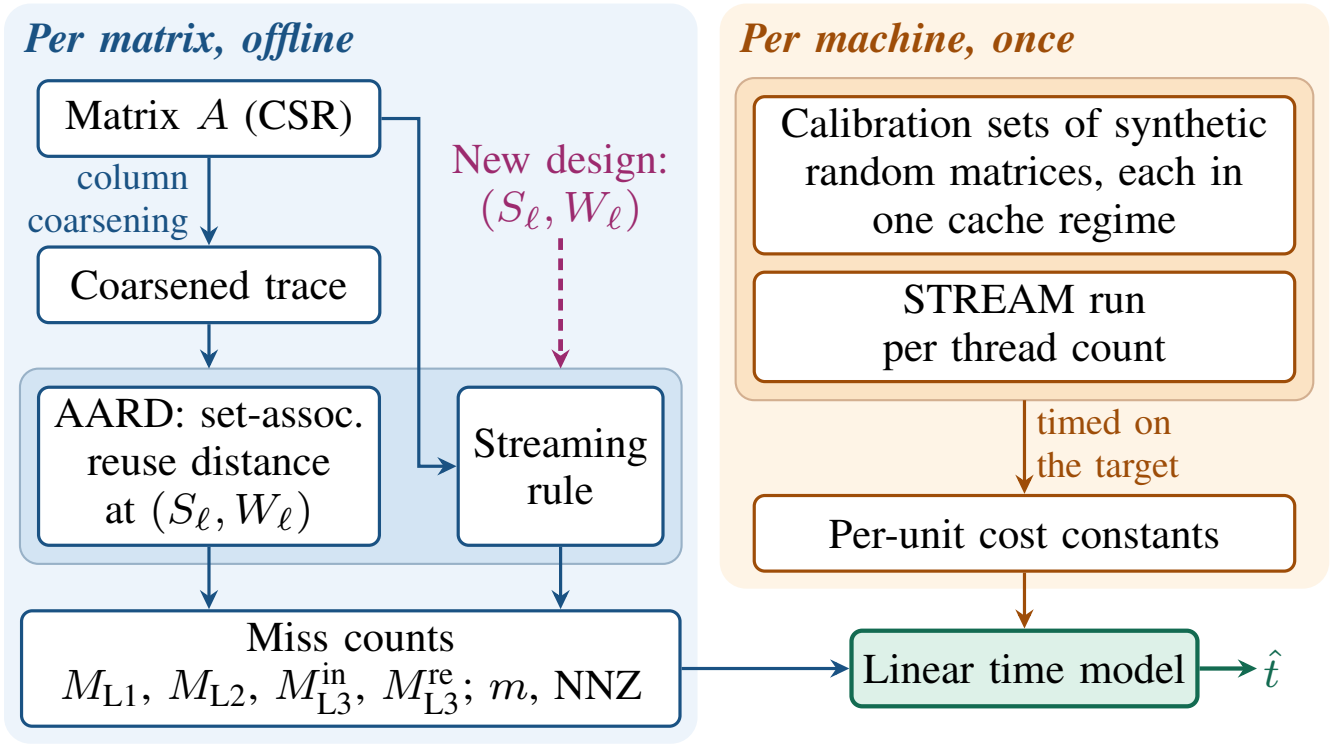
\begin{figure}[t]
\centering
\begin{tikzpicture}[
  font=\footnotesize,
  >={Stealth[length=3.6pt, width=3.4pt]},
  box/.style={draw, fill=white, line width=0.6pt, rounded corners=2pt, align=center,
              inner sep=2.2pt, minimum height=0.5cm},
  mbox/.style={box, draw=ovMatLine},
  cbox/.style={box, draw=ovMacLine, inner xsep=3.2pt},
  flow/.style={->, line width=0.6pt},
  mflow/.style={flow, draw=ovMatLine},
  cflow/.style={flow, draw=ovMacLine},
  note/.style={font=\scriptsize, inner sep=1pt, align=center},
  lane/.style={rounded corners=5pt, inner sep=0pt},
  lanetitle/.style={font=\footnotesize\itshape\bfseries, inner sep=0pt, anchor=north west},
]
\node[mbox, minimum width=2.26cm] (A) at (0,0) {Matrix $A$ (CSR)};
\node[mbox, minimum width=2.26cm] (trace) at (0,-1.1) {Coarsened trace};
\node[mbox, text width=2.1cm] (rd) at (0,-2.3) {AARD: set-assoc.\\reuse distance\\at $(S_\ell, W_\ell)$};
\path let \p1 = ($(rd.north)-(rd.south)$) in
  node[mbox, text width=1.2cm, minimum height=\y1-0.6pt, anchor=west] (st)
    at ($(rd.east)+(0.5,0)$) {Streaming\\rule};
\node[fit=(rd)(st), inner sep=3pt] (lvl) {};
\path let \p1 = ($(lvl.east)-(lvl.west)$) in
  node[mbox, minimum width=\x1-0.6pt, anchor=north] (miss) at ($(lvl.south)+(0,-0.3)$)
    {Miss counts\\$M_{\text{L1}}$, $M_{\text{L2}}$, $M^{\text{in}}_{\text{L3}}$, $M^{\text{re}}_{\text{L3}}$; $m$, NNZ};
\coordinate (gx) at ($(rd.east)!0.5!(st.west)$);
\node[note, font=\footnotesize, text=ovDSE] (geo) at ($(st.center |- A.south)+(0,-0.2)$) {New design:\\$(S_\ell, W_\ell)$};
\draw[mflow] (A) -- node[note, left=2.5pt, align=right, text=ovMatLine] {column\\coarsening} (trace);
\draw[mflow] (trace) -- (lvl.north -| trace);
\draw[mflow] (A.east) -| (gx) -- (st.west);
\draw[->, draw=ovDSE, line width=0.9pt, dash pattern=on 2.2pt off 1.6pt] (geo.south) -- (geo.south |- lvl.north);
\draw[mflow] (rd.south) -- (rd.south |- miss.north);
\draw[mflow] (st.south) -- (st.south |- miss.north);
\coordinate (xR) at ($(lvl.east)+(0.47,0)$);
\node[cbox, text width=3.35cm, anchor=north west] (cal) at ($(xR |- A.north)+(0,-3pt)$)
  {Calibration sets of synthetic\\random matrices, each in\\one cache regime};
\node[cbox, text width=3.35cm, anchor=north] (stream) at ($(cal.south)+(0,-0.1)$) {STREAM run\\per thread count};
\node[fit=(cal)(stream), inner sep=3pt] (meas) {};
\node[cbox, text width=3.35cm, anchor=north] (const) at ($(meas.south)+(0,-0.62)$) {Per-unit cost constants};
\draw[cflow] (meas) -- node[note, right=1pt, align=left, text=ovMacLine] {timed on\\the target} (const);
\coordinate (top) at ($(A.north)+(0,0.5)$);
\coordinate (Lnw) at ($(lvl.west |- top)+(-3pt,0)$);
\coordinate (Lse) at ($(lvl.east |- miss.south)+(3pt,-3pt)$);
\coordinate (Rnw) at ($(meas.west |- top)+(-3pt,0)$);
\coordinate (Rse) at ($(meas.east |- const.south)+(3pt,-3pt)$);
\begin{scope}[on background layer]
  \node[lane, fill=ovMatFill, fit=(Lnw)(Lse)] (L) {};
  \node[lane, fill=ovMacFill, fit=(Rnw)(Rse)] (R) {};
  \filldraw[fill=ovMatGroup, draw=ovMatLine!45, line width=0.4pt, rounded corners=3.5pt] (lvl.south west) rectangle (lvl.north east);
  \filldraw[fill=ovMacGroup, draw=ovMacLine!45, line width=0.4pt, rounded corners=3.5pt] (meas.south west) rectangle (meas.north east);
\end{scope}
\node[lanetitle, text=ovMatLine] at ($(L.north west)+(4pt,-3.5pt)$) {Per matrix, offline};
\node[lanetitle, text=ovMacLine] at ($(R.north west)+(4pt,-3.5pt)$) {Per machine, once};
\node[box, draw=ovModLine, fill=ovModFill, line width=0.8pt] (tm) at (const |- miss) {Linear time model};
\node[right=0.38cm of tm, inner sep=1pt, text=ovModLine] (that) {$\hat{t}$};
\draw[mflow] (miss) -- (tm);
\draw[cflow] (const) -- (tm);
\draw[flow, draw=ovModLine, line width=0.8pt] (tm) -- (that);
\end{tikzpicture}
\caption{Overview. Left (\S\ref{sec:cache_modeling}): AARD on the coarsened input-vector trace and a streaming rule give the misses at each cache level $\ell$ ($S_\ell$ sets, $W_\ell$ ways); $M^{\text{in}}_{\text{L3}}$ counts L3 lines read in address order, $M^{\text{re}}_{\text{L3}}$ re-reads of $x$. Right (\S\ref{sec:time_model}): timed calibration sets and STREAM~\cite{mccalpin1995stream} give the constants. A new geometry (dashed) changes the miss counts; the constants are remeasured unless they carry over, as for the L3 cut of \S\ref{sec:dse}.}
\Description{Flow diagram with two shaded lanes. The left lane, per matrix and offline, goes from the sparse matrix through column coarsening to a coarsened trace, then to AARD, a set-associative reuse distance, and a streaming rule evaluated per cache level, and ends in per-level miss counts. A dashed arrow marked as a new design that changes the sets and ways enters the per-level step. The right lane, per machine and once, takes calibration sets of synthetic random matrices and a STREAM run per thread count, timed on the target, to the cost constants. Both lanes feed a linear time model that outputs the predicted time.}
\label{fig:overview}
\end{figure}

In this paper, we develop an analytical model of SpMV execution time: a compute cost that scales with the rows and nonzeros of the matrix, plus a memory cost that prices the cache misses at each level of the hierarchy (\S\ref{sec:methodology}). The miss counts come from a set-associative reuse-distance analysis of the matrix (AARD), and the cost constants are computed once per machine based on measurements on real target machine or based on simulations for a target design on a handful of synthetic matrices (Fig.~\ref{fig:overview}). The model predicts SpMV time more accurately than a state-of-the-art feature-based ML model~\cite{yesil2023wise} and than a simulation-based analytical model~\cite{trotter2020cache}.

We make the following contributions:
\begin{itemize}
    \item \textbf{An analytical SpMV time model with measured constants.} We develop an analytical performance model driven by matrix dimensions and set-associative miss counts. For target machines, the model's coefficients are directly measured on the hardware using a small number of synthetic matrices that span the cache regimes (\S\ref{sec:methodology}).
    \item \textbf{Hardware design-space exploration on a real machine.} For available baseline machines, we change the architecture, cutting the L3 to 6 of its 11 ways with Intel Cache Allocation Technology, and predict from the baseline machine's constants how each class of SuiteSparse matrices slows down. The footprint class that takes the slowdown is the one the model points to, and the predicted slowdowns are within a few percent of the measured ones on average, without running a single matrix on the modified machine (\S\ref{sec:dse}). For completely new designs, a handful of simulations would be enough to compute our model constants.
\end{itemize}

\section{Background}
\label{sec:background}

\subsection{SpMV and the CSR Format}

Sparse Matrix-Vector Multiplication (SpMV), computing $y = Ax$ where $A \in \mathbb{R}^{m \times n}$ is a sparse matrix with $\text{NNZ}$ nonzero entries, is one of the most widely used kernels in scientific computing~\cite{saad2003iterative}.
In the Compressed Sparse Row (CSR) format, $A$ is stored using three arrays: \texttt{rowptr} (length $m+1$), \texttt{colind} (length $\text{NNZ}$), and \texttt{values} (length $\text{NNZ}$).
The SpMV kernel iterates over rows, and for each row~$i$, accumulates products $A_{ij} \cdot x_j$ by traversing the \texttt{colind} array to index into the dense vector~$x$ (Alg.~\ref{alg:spmv}).

This access pattern creates two distinct memory behaviors.
The \texttt{values}, \texttt{colind}, and \texttt{rowptr} arrays are read sequentially, and the output vector~$y$ is written once per row in order---a streaming pattern with strong spatial locality.
In contrast, accesses to the input vector~$x$ are determined by the column indices of the nonzeros, producing an \emph{irregular} pattern that depends entirely on the sparsity structure of~$A$.
Streaming miss counts follow directly from $m$ and $\text{NNZ}$ (roughly one miss per cache line) and are folded into the per-level miss counts; predicting SpMV performance therefore reduces to predicting the cost of the irregular $x$-vector accesses.

\subsection{Set-Associative Caches}

A multi-level cache hierarchy (L1, L2, L3) bridges the latency gap between the CPU and main memory.
Each cache level is organized as a \emph{set-associative} structure with $S$ sets and $W$ ways (associativity).
A memory address maps to a specific set $s = (\text{addr} / B) \bmod S$, where $B$ is the cache line size, and competes with other addresses in the same set for $W$ available slots.

Of the three classical miss types~\cite{hill1989evaluating}, compulsory (first-touch) and capacity misses occur in any cache of the given size; conflict misses are specific to the set-associative organization, arising when more than $W$ distinct lines map to the same set while other sets have room.

For regular access patterns like streaming, hardware prefetchers hide most of the miss latency.
The irregular $x$-vector accesses in SpMV, however, interact with the cache's set structure directly, and the same trace can produce conflict misses in one organization and none in another.
We therefore model caches in their general, set-associative form. The set-associative form counts conflict misses wherever the trace produces them, and it applies to cache-organization questions such as associativity and way-partitioning, which a fully-associative model cannot represent.

\subsection{Classical Reuse Distance}

Reuse distance (RD) measures the number of distinct memory references between two consecutive accesses to the same cache line~\cite{mattson1970evaluation, ding2003predicting}.
Under a \emph{fully associative} LRU cache with capacity $C$ lines, an access with reuse distance less than $C$ results in a hit; otherwise, it is a miss.

\begin{figure}[t]
\centering
\includegraphics[width=0.99\linewidth]{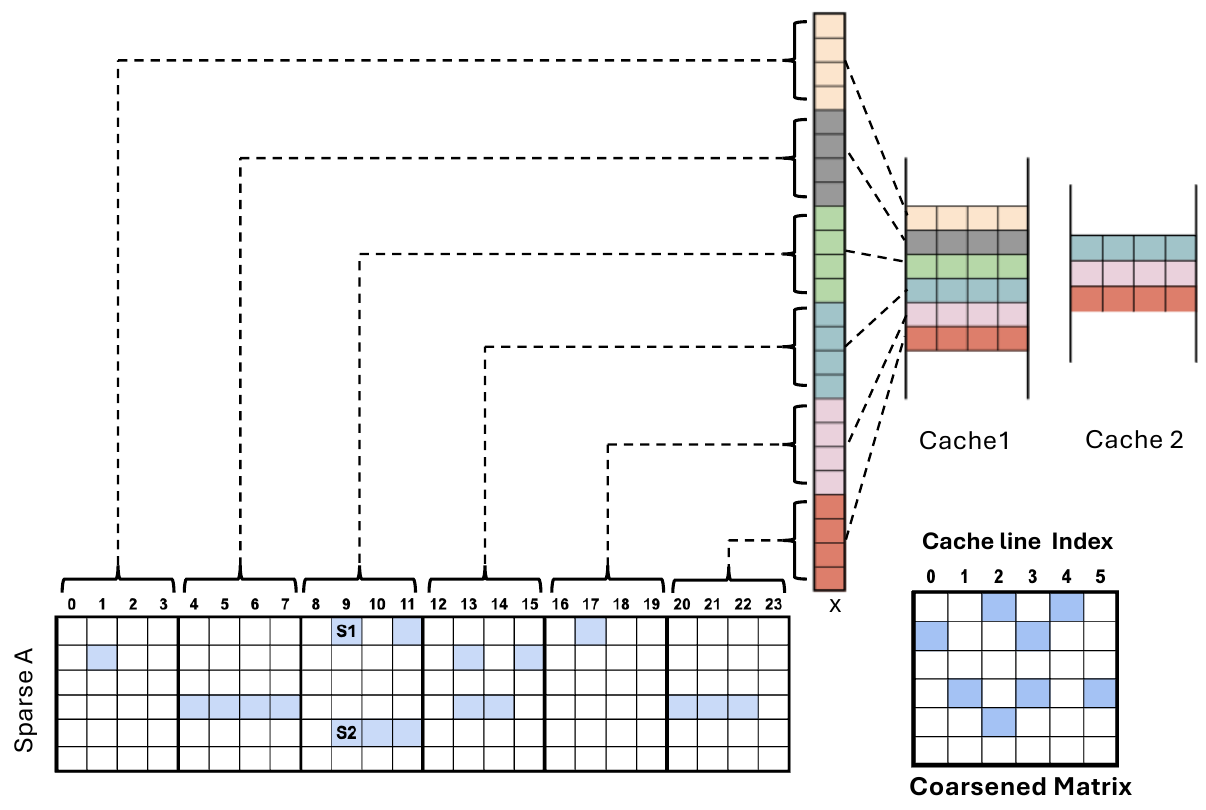}
\caption{Column coarsening and reuse distance on the input-vector trace of SpMV. Consecutive columns of $A$ are grouped into cache lines of four elements (braces), giving the coarsened matrix on the right, whose column indices in row order form the access trace; a line touched more than once within a row counts once. S1 and S2 read the same element of $x$ (cache line~2); five distinct lines are accessed between them, so RD\,=\,5. Cache~1 (6 lines) still holds the line, a hit; Cache~2 (3 lines) does not, a miss.}
\Description{Diagram showing a sparse matrix whose columns are grouped into four-element cache lines, the resulting coarsened matrix, and the access trace with a reuse distance of five marked between two reads of the same line; a six-line cache hits and a three-line cache misses.}
\label{fig:rd_trace}
\label{fig:coarsening}
\end{figure}

Fig.~\ref{fig:rd_trace} illustrates reuse distance on the input-vector access trace of SpMV, with four $x$ elements per cache line. The trace shows two references (S1, S2) to the same cache line.
Five distinct cache lines are accessed in between, yielding a reuse distance of~5.
A cache with capacity~$> 5$ lines produces a hit; a smaller cache produces a miss.

Classical RD analysis characterizes locality from a single trace, independently of the cache architecture.
However, it assumes a fully associative cache, which does not exist in modern hardware beyond small TLBs.
By treating the entire cache as a single pool, RD analysis \emph{overestimates} hits, declaring a hit whenever fewer than $C$ distinct lines have been accessed since the last reference and ignoring the possibility that many of those accesses mapped to the \emph{same set}, evicting the target line despite ample capacity in other sets.
For SpMV, where the irregular column structure can create severe hot-set contention, this discrepancy is significant.

\subsection{Related SpMV Performance Models}
State-of-the-art SpMV performance models, such as WISE~\cite{yesil2023wise}, rely on statistical machine learning trained over high-dimensional feature sets. WISE extracts over 65 structural metrics—including tile-based non-zero distributions, row-length variances, and sparsity profiles—to characterize input matrices. While effective for empirical classification, purely structural metrics describe matrix sparsity rather than microarchitectural interactions. Consequently, two matrices with distinct structural statistics but identical cache access footprints land far apart in feature-engineered spaces, obscuring the underlying physical drivers of performance.

In contrast, we develop an analytical model for SpMV execution time, modeling the cost of cache misses at each level in the cache hierarchy, with target-specific parameters determined via experimental SpMV measurements on the target platform using a handful of sparse matrices.

\subsection{Problem Statement}

We address the following problem: given a target machine's cache hierarchy parameters (sizes, associativity, number of sets at each level), develop a performance model to predict the SpMV execution time for any given sparse matrix.



\section{Methodology}
\label{sec:methodology}

We model SpMV execution time as the sum of a compute and a memory component,
\begin{equation}
\label{eq:overview}
\begin{aligned}
T_{\text{exec}} &= T_{\text{compute}} + T_{\text{memory}}, \\
T_{\text{compute}} &= c_0 + c_m\, m + c_{\text{NNZ}}\, \text{NNZ}, \\
T_{\text{memory}} &= c_{\text{L1}} M_{\text{L1}} + c_{\text{L2}} M_{\text{L2}} + c_{\text{L3}} M^{\text{re}}_{\text{L3}} + p_{\text{bw}} M^{\text{in}}_{\text{L3}},
\end{aligned}
\end{equation}
where the compute cost scales with the row count $m$ and the nonzero count NNZ, and the memory cost accounts for the modeled L1, L2 and L3 misses of both the streaming CSR arrays and the indirect input-vector accesses; L3 lines read in address order ($M^{\text{in}}_{\text{L3}}$), which the prefetcher fetches ahead of use. Its cost is set based on the measured streaming bandwidth $p_{\text{bw}}$, and re-reads of the input vector ($M^{\text{re}}_{\text{L3}}$) at a latency cost. \S\ref{sec:cache_modeling} derives the miss counts and \S\ref{sec:time_model} the time model and how its constants are measured.

\subsection{Cache Modeling} 
\label{sec:cache_modeling}

For SpMV, total cache misses decompose into two sources: the irregular accesses to the input vector~$x$, and the streaming accesses to the CSR arrays (\texttt{values}, \texttt{colind}, \texttt{rowptr}) and the output vector~$y$.
We compute the input-vector misses via a set-associative reuse-distance pass on a coarsened access trace (\S\ref{sec:aard}), and the streaming misses analytically from the array sizes (\S\ref{sec:streaming}).
Parallel extensions follow in \S\ref{sec:parallel}.

\subsubsection{Input Miss Computation}
\label{sec:aard}

To model input-vector accesses at cache-line granularity, we first simplify the CSR column stream by filtering out repeated cache-line references within each row. Next, we evaluate this coarsened trace using Associativity-Aware Reuse Distance (AARD). Since only distinct lines mapping to the exact same cache set compete for capacity, AARD uses this set-specific distance to classify every repeated reference as either a hit or a conflict miss, while marking first-time accesses as cold misses. By applying this procedure to the geometry of each cache level, we extract accurate, per-level input-vector miss counts.

\textit{Trace construction via column coarsening.}
Because memory is accessed at cache-line granularity—where a 64-byte line holds $16$ single-precision or $8$ double-precision elements—recording individual element accesses would artificially inflate reuse distances. Multiple nonzeros in a single row that fall within the same cache line generate at most one cache miss. 

To capture this, we apply \emph{column coarsening}. Each column index~$j$ in the CSR \texttt{colind} array is mapped to its cache-line index, $c = \lfloor j / B \rfloor$. We then remove any duplicate cache-line indices within each row. Concatenating these unique indices sequentially across all rows forms the \emph{coarsened access trace}, providing a compact representation of the input vector's memory footprint. 

Fig.~\ref{fig:coarsening} illustrates this process, assuming for the example a cache line of four elements.
Consecutive columns are grouped into cache-line-sized blocks, producing a coarsened matrix whose distinct column indices per row form the access trace.


\textit{Associativity-aware reuse distance (AARD)}
In a set-associative cache with $S$ sets and associativity $W$, each cache-line address maps to a specific set $s = \text{cache\_line\_addr} \bmod S$. Because a cache line can only be evicted by other lines mapping to the \emph{same set}, AARD tracks reuse distances within each set independently.

For any two consecutive accesses to the same coarsened column~$c$, AARD counts the number of \emph{distinct sibling columns}—intervening accesses that map to the same cache set ($c' \bmod S = c \bmod S$). We classify each access as follows:
\begin{itemize}
    \item \textit{Cold miss:} $c$ has not been accessed before.
    \item \textit{Conflict miss:} The distinct sibling count is $\geq W$ (the line was evicted due to set contention).
    \item \textit{Hit:} The distinct sibling count is $< W$.
\end{itemize}

\begin{figure}[t]
\centering
\includegraphics[width=0.99\linewidth]{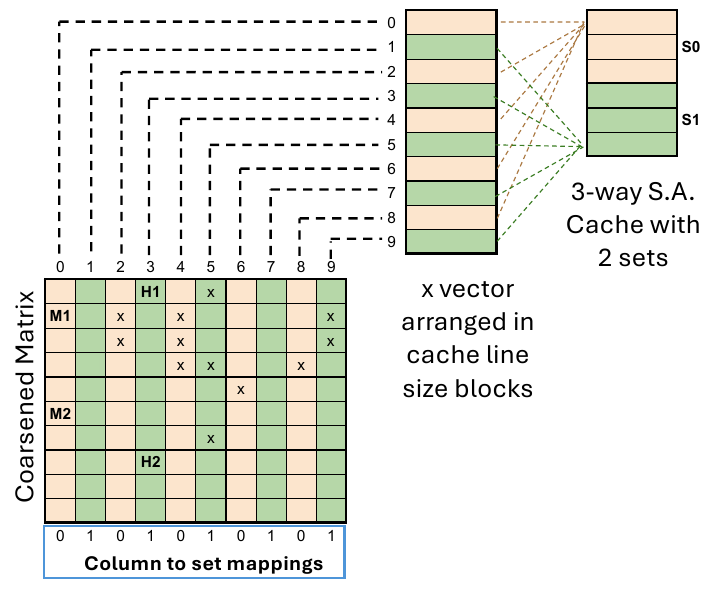}
\caption{AARD on a coarsened SpMV trace. H1/H2: 2 siblings $<$ 3-way associativity $\Rightarrow$ hit. M1/M2: 4 siblings $\geq$ 3 $\Rightarrow$ conflict miss.}
\Description{Diagram of a coarsened access trace with two highlighted reuse pairs; the first has two same-set siblings between its accesses and is a hit, the second has four and is a conflict miss under three-way associativity.}
\label{fig:aard}
\end{figure}

Fig.~\ref{fig:aard} illustrates this on a trace with 3-way associativity. Between the H1 and H2 accesses, only 2 distinct siblings appear; since this is below the associativity threshold, the reuse is a hit. Conversely, the M1 and M2 interval contains 4 siblings, exceeding the threshold and triggering a conflict miss.

\begin{algorithm}[t]
\footnotesize
\caption{AARD: computing associativity-aware cache misses from a coarsened SpMV access trace.}
\label{alg:aard}
\begin{algorithmic}[1]
\REQUIRE trace $\mathcal{T}$, num\_sets $S$, associativity $W$
\ENSURE conflict\_misses, cold\_misses
\STATE Initialize last\_seen $\leftarrow$ empty map
\FOR{each position $t$ with column $c = \mathcal{T}[t]$}
    \IF{$c \notin$ last\_seen}
        \STATE cold\_misses $\leftarrow$ cold\_misses $+ 1$
    \ELSE
        \STATE prev $\leftarrow$ last\_seen[$c$]
        \STATE siblings $\leftarrow \{\mathcal{T}[i] : \text{prev} < i < t,\; \mathcal{T}[i] \bmod S = c \bmod S\}$
        \IF{$|\text{siblings}| \geq W$}
            \STATE conflict\_misses $\leftarrow$ conflict\_misses $+ 1$
        \ENDIF
    \ENDIF
    \STATE last\_seen[$c$] $\leftarrow t$
\ENDFOR
\end{algorithmic}
\end{algorithm}

Algorithm~\ref{alg:aard} formalizes this procedure. For every trace access, the algorithm identifies the previous occurrence of that column, counts distinct siblings in the intervening window, and classifies the access accordingly. This process runs independently for the L1, L2, and L3 caches using their specific $(S, W)$ parameters. Note this models an LRU replacement policy, which effectively approximates the pseudo-LRU policies used in modern x86 hardware.

Unlike classical reuse distance (RD), which compares the \emph{total} distinct intervening accesses against the global cache capacity, AARD compares only \emph{sibling} accesses against the per-set associativity. This crucial distinction captures conflict misses that classical RD ignores. For example, in a 32~KB 8-way L1 cache (64 sets, 512-line capacity), 200 distinct lines might fall between two references to a target line. If 9 of those map to the target's set, classical RD evaluates $200 < 512$ and incorrectly predicts a hit; AARD recognizes that 9 siblings overflow the 8-way associativity and correctly flags an eviction.


\subsubsection{Streaming Misses and Total Cache-Miss Model}
\label{sec:streaming}

The CSR arrays (\texttt{values}, \texttt{colind}, \texttt{rowptr}) and the output vector~$y$ are accessed sequentially, incurring one miss per cache line, where $B$ is the cache-line width in elements (16 for 4-byte values). 
\begin{equation}
\label{eq:streaming}
\begin{aligned}
M_{\text{stream}} &= M_{\text{csr}} + M_y \\
M_{\text{csr}} &= (2\,\text{NNZ} + m) / B \\
M_y &= m / B
\end{aligned}
\end{equation}


SpMV is usually called repeatedly on the same matrix, as inside an iterative solver such as conjugate gradient (CG), which is also how we time it (\S\ref{sec:setup}); streaming data that fits in a cache level is then served from it on the next call. We therefore count as misses only the part of the stream that does not fit. For level $\ell$ with capacity $C_\ell$ and footprint $P$, both in lines, $M^{\text{stream}}_\ell = \max\!\big(0, 1 - C_\ell/P\big)\, M_{\text{stream}}$.

\textit{Footprint and capacity in the residency rule.}
$P$ comprises the CSR arrays, the output vector and the input vector. In a parallel run, the rule is applied to each thread at the private caches of its core. So for L1 and L2, $P$ is one thread's part of the CSR arrays and of the output vector, plus the whole input vector; this holds also when SMT places two threads on a core, where only their input-vector traces are merged (\S\ref{sec:parallel}). The L3 is shared, so its $P$ is the data of all the threads using it. The L3 capacity needs one adjustment. We treat the L3 as non-inclusive of the private L2s, so a line that sits in an L2 is not also stored in the L3. The L2s therefore act as extra room for the stream, on top of the L3 itself. We account for this by adding the L2s of the cores that share the L3, so the effective capacity of one L3 is $C_{\text{L3}} = \text{L3} + n_{\text{cores}}\,\text{L2}$. Here $n_{\text{cores}}$ is the number of active cores sharing the L3. It is one in sequential execution, and in our parallel runs it is all of them.

\textit{Total cache-miss model.}
The total cache misses at each level combine the AARD-predicted input-vector misses with the analytically modeled streaming misses:
\begin{equation}
\label{eq:total}
M_{\ell} = \underbrace{M^{\text{AARD}}_{\ell}(x)}_{\text{input vector}} + \underbrace{M^{\text{stream}}_{\ell}(\text{CSR}, y)}_{\text{CSR arrays + output}}
\end{equation}
where $\ell \in \{\text{L1}, \text{L2}, \text{L3}\}$. These three miss counts ($M_{\text{L1}}$, $M_{\text{L2}}$, $M_{\text{L3}}$) account for the memory traffic in the runtime prediction pipeline (\S\ref{sec:time_model}).

\subsubsection{Modeling Parallel SpMV}
\label{sec:parallel}

For parallel SpMV across $T$ threads, rows are partitioned using non-zero-balanced (NNZ-balanced) partitioning: consecutive rows are assigned to threads such that each receives approximately $\text{NNZ}/T$ nonzeros (computed via a prefix sum on \texttt{rowptr}). Threads are bound to the $N_c$ physical cores in order, thread $t$ on core $t \bmod N_c$ (\S\ref{sec:setup}), so with SMT threads $t$ and $t + N_c$ run on the same core. Threads execute concurrently, and overall execution time is dictated by the \emph{bottleneck thread}—the thread executing the highest cache workload. Consequently, parallel miss counts at each cache level are determined by the maximum traffic within its sharing domain: across the threads for the L1/L2 caches, which are private to a core, and across physical L3 domains for the shared L3.

\textit{Private cache AARD traffic (L1, L2): max across threads.}
Each thread's assigned rows yield a distinct sub-trace of the coarsened access sequence. The L1 and L2 are private to a core, and the two SMT threads of a core share them. For each core we therefore merge the sub-traces of its threads round-robin into one interleaved trace and evaluate it with AARD at the L1 and L2 parameters, charging each miss to the thread that issued the access; a core that runs a single thread keeps that thread's sub-trace. The effective private cache miss counts are governed by the bottleneck thread:
\begin{equation}
\label{eq:par_l1_l2}
M^{\text{AARD}}_{\text{L1}} = \max_{t} M^{\text{AARD}}_{\text{L1}, t}, \qquad M^{\text{AARD}}_{\text{L2}} = \max_{t} M^{\text{AARD}}_{\text{L2}, t}
\end{equation}
where $t \in \{0, \dots, T-1\}$ indexes the threads, and $M^{\text{AARD}}_{\ell, t}$ is the number of AARD misses charged to thread $t$ at level $\ell$.

\textit{Shared cache AARD traffic (L3): max across L3 instances.}
On single-L3 architectures, all $T$ threads share a unified L3 cache. We model this concurrent access by merging the per-thread sub-traces round-robin into a single interleaved trace, which AARD evaluates using the L3 parameters.

On multi-L3 architectures—such as AMD Zen processors organized into Core Complexes (CCXs) with separate L3 slices—threads are grouped by the CCX of the core they run on. For each CCX $g$, the sub-traces of its $n_g$ threads are merged into an interleaved trace, and AARD evaluates each CCX independently. The effective per-thread L3 miss count is determined by the bottleneck CCX, each CCX normalized by its own thread count:
\begin{equation}
\label{eq:par_l3}
M^{\text{AARD}}_{\text{L3}} = \max_{g} \frac{M^{\text{AARD}}_{\text{L3}, g}}{n_g}
\end{equation}
The division by $n_g$ converts the aggregate miss count of a CCX to a per-thread basis, ensuring consistency with the per-thread granularity of $M^{\text{AARD}}_{\text{L1}}$ and $M^{\text{AARD}}_{\text{L2}}$. The CCXs do not all serve the same number of threads (seven or eight on our AMD machines, where $T = 2N_c - 1$), so each is divided by its own count rather than by the average over the CCXs. On single-L3 platforms there is one group with $n_g = T$, and Eq.~\eqref{eq:par_l3} is the miss count of the merged trace divided by $T$.

\textit{Parallel streaming traffic (L1, L2, L3).}
Streaming traffic is similarly modeled using the bottleneck thread or CCX across each sharing domain:
\begin{align}
\label{eq:par_stream_l12}
M^{\text{stream}}_{\ell} &= \max\!\big(0, 1 - C_{\ell}/P_{\ell}\big)\,\frac{2\,\text{NNZ}/T + 2\,m^{\text{thr}}_{\max}}{B} \\
\label{eq:par_stream_l3}
M^{\text{stream}}_{\text{L3}} &= \max_{g}\, \frac{1}{n_g}\, \max\!\big(0, 1 - C_{\text{L3}}/P_{g}\big)\,\frac{2\,\text{NNZ}_g + 2\,m_g}{B}
\end{align}
for $\ell \in \{\text{L1}, \text{L2}\}$ in Eq.~\eqref{eq:par_stream_l12}, where $m^{\text{thr}}_{\max} = \max_t m_t$ is the maximum row count assigned to any single thread, $\text{NNZ}_g$ and $m_g$ are the nonzeros and rows assigned to the threads of CCX $g$, and the capacity fraction is that of \S\ref{sec:streaming} with $P_{\ell}$ the streamed data of the bottleneck thread (L1, L2) and $P_g$ that of CCX $g$, each plus the input vector. As in Eq.~\eqref{eq:streaming}, the $2\,\text{NNZ}$ lines are the values and column indices and the $2\,m$ lines are the row pointers and the output vector. Because NNZ-balanced partitioning balances nonzeros by construction, a thread's share of the $2\,\text{NNZ}$ term is taken as $1/T$, whereas row counts require an explicit maximum due to structural irregularity. The $1/n_g$ factor in Eq.~\eqref{eq:par_stream_l3} gives the L3 streams the per-thread scaling of Eq.~\eqref{eq:par_l3}. The split of the L3 misses into in-order lines and re-reads (\S\ref{sec:time_model}) is likewise made per CCX, with the one pass over $x$ counted as $(m/B)/n_g$ lines per thread, and the model takes the largest in-order count and the largest re-read count over the CCXs.

\subsection{Execution-Time Prediction and Calibration}
\label{sec:time_model}

The parallel model is built on a single-thread model, whose constants are measured first and carried into the parallel model (\S\ref{sec:calibration}). For one thread, we model SpMV execution time $\hat{t}$ as a linear combination of fundamental computational work and cache miss latencies across the memory hierarchy:
\begin{equation}
\label{eq:lr}
\begin{split}
\hat{t} &= c_0 + c_m\, m + c_{\text{NNZ}} \,\text{NNZ} + c_{\text{L1}} M_{\text{L1}} + c_{\text{L2}} M_{\text{L2}} \\
&\quad + c_{\text{L3}} M^{\text{re}}_{\text{L3}} + p_{\text{bw}} M^{\text{in}}_{\text{L3}}
\end{split}
\end{equation}
where the inputs represent computational scale ($m$ and $NNZ$) and analytical miss counts obtained via~\eqref{eq:total}, while the constants ($c_k$) represent hardware-specific cost coefficients (described below). The non-zero count ($\text{NNZ}$) bounds the core floating-point multiply-accumulate operations, whereas $m$ captures per-row loop and control overhead (e.g., accumulator initialization, \texttt{rowptr} indexing, and output vector stores).

\textit{In-order and re-read L3 misses.}
Not all L3 misses cost the same: lines read in address order are fetched ahead of use by the hardware prefetcher, while out-of-order reads pay the full latency, so we split the L3 misses of Eq.~\eqref{eq:total} by access order. The \emph{in-order} misses $M^{\text{in}}_{\text{L3}} = M^{\text{stream}}_{\text{L3}} + \min\!\big(M^{\text{AARD}}_{\text{L3}}(x), m/B\big)$ are the streamed CSR and output lines plus one pass over $x$ ($x$ occupies $m/B$ lines, so its in-order misses are at most that; the minimum takes the smaller count when AARD misses on fewer lines), and the \emph{re-reads} $M^{\text{re}}_{\text{L3}} = M_{\text{L3}} - M^{\text{in}}_{\text{L3}}$ are the remaining input-vector misses (a matrix that misses each line of $x$ at most once has none). The cost of accessing an in-order line is based on $p_{\text{bw}}$, the time to transfer one 64-byte line at the machine's streaming bandwidth, measured with STREAM at the thread count of the run (one thread in the sequential stage, $T$ in parallel; \S\ref{sec:setup}), which is not calibrated; $c_{\text{L3}}$ accounts only for the re-reads, the AARD-counted misses on $x$ beyond its first pass.

\subsubsection{Calibration Benchmark Dataset}
\label{sec:calibset}

The predictive model's cost coefficients are determined via empirically measured SpMV runtimes using a small set of synthetic matrices whose sizes are derived from the target machine's cache sizes, so that each one falls in a single cache regime.

The matrices are \emph{random}: square, with the same number $k$ of nonzeros in every row and columns drawn uniformly at random, so the input-vector accesses have no locality beyond what the cache capacity provides.

A \emph{calibration set} is six random matrices: three in-L1 and one each in the L1--L2, L2--L3 and beyond-L3 regimes. Each matrix is executed on the target hardware to measure SpMV runtimes. A matrix is placed in a regime by its working set, considering the vectors that CG keeps live plus the values and column indices. The in-L1 matrices fit in L1. The L1--L2 matrix fits in L2 while its input vector does not fit in L1; the L2--L3 matrix fits in L3 while its input vector does not fit in L2; the beyond-L3 matrix has an input vector larger than the whole L3.

\subsubsection{Coefficient Calibration via Cache Regimes}
\label{sec:calibration}

Calibration has two stages. The first, sequential stage measures the constants of Eq.~\eqref{eq:lr} at one thread; the second keeps them and measures four parallel constants on top of them (\emph{Parallel calibration}, below). The coefficients in Eq.~\eqref{eq:lr} represent effective per-unit costs: $c_m$ and $c_{\text{NNZ}}$ the row setup and floating-point work, $c_{\text{L1}}, c_{\text{L2}}, c_{\text{L3}}$ the effective cache miss latencies (incorporating hardware prefetching and memory-level parallelism; $c_{\text{L3}}$ for the re-reads), and $c_0$ captures fixed per-call kernel invocation overhead. The in-order cost $p_{\text{bw}}$ is measured beforehand and enters the calibration as a known term.

Standard statistical regression over multi-level miss counts often suffers from multicollinearity, yielding uninterpretable or negative cost coefficients. To guarantee physically meaningful costs, we isolate each coefficient with a matrix from its own \emph{cache regime}. For example, a matrix in the L1--L2 regime exceeds L1 but fits within L2; it has no L2 or L3 capacity misses, so its memory stalls stem from L1 misses alone, which isolates $c_{\text{L1}}$.

Each matrix's measured time first has its in-order cost $p_{\text{bw}} M^{\text{in}}_{\text{L3}}$ subtracted. Each calibration set is then solved exactly, in two sequential steps:
\begin{enumerate}
\item \textbf{Overhead and Computation Coefficients ($c_0, c_m, c_{\text{NNZ}}$):} The three in-L1 matrices incur no capacity misses, so $t = c_0 + c_m m + c_{\text{NNZ}} \text{NNZ}$ for each of them, a $3 \times 3$ linear system. Sets whose system is ill-conditioned (normalized $|\det| < 0.15$) are not used.

\item \textbf{Cache Miss Costs ($c_{\text{L1}}, c_{\text{L2}}, c_{\text{L3}}$):} Calibrated sequentially from the L1--L2, L2--L3, and beyond-L3 matrices. For each level $\ell$, $c_{\ell}$ is the residual latency per miss:
\begin{equation}
c_{\ell} = \frac{t - \hat{t}_{<\ell}}{M_{\ell}}
\end{equation}
where $\hat{t}_{<\ell}$ accounts for all previously calibrated terms (invocation overhead, computational work, and lower-level cache penalties), and at the L3 level $M_{\ell}$ is the re-read count $M^{\text{re}}_{\text{L3}}$.
\end{enumerate}
\textit{A worked example.}
Take one calibration set of Intel-Server, where $p_{\text{bw}} = 4.36$\,ns per line. The three in-L1 matrices (540, 150 and 280 rows) solve the $3 \times 3$ system to $c_0 = 382$\,ns, $c_m = 0.59$\,ns and $c_{\text{NNZ}} = 0.75$\,ns. The L1--L2 matrix has $m = \text{NNZ} = 14{,}387$, runs in 27.00\,$\mu$s, and has 900 in-order L3 lines and 9{,}672 L1 misses: removing the in-order cost leaves $27.00\,\mu\text{s} - 900 \times 4.36\,\text{ns} = 23.08\,\mu\text{s}$, the compute terms account for $c_0 + c_m m + c_{\text{NNZ}}\,\text{NNZ} = 0.38 + 8.41 + 10.74 = 19.53\,\mu\text{s}$, and the remainder gives $c_{\text{L1}} = (23.08 - 19.53)\,\mu\text{s} \,/\, 9{,}672 = 0.37$\,ns. The L2--L3 matrix ($m = \text{NNZ} = 496{,}297$) runs in 1{,}882\,$\mu$s; removing its in-order cost (31{,}019 lines, 135\,$\mu$s), compute terms (661\,$\mu$s) and L1 misses (611{,}762 at $c_{\text{L1}}$, 224\,$\mu$s) leaves 862\,$\mu$s for 350{,}333 L2 misses, so $c_{\text{L2}} = 2.46$\,ns. The beyond-L3 matrix runs in 746.9\,ms; after its in-order cost (27.5\,ms), compute terms (31.7\,ms), L1 misses (13.3\,ms) and L2 misses (87.9\,ms), 586.5\,ms remain for 16.72 million re-reads, so $c_{\text{L3}} = 35.1$\,ns.

A set is used only if every constant it solves to is positive. The model's constants are the per-coefficient median over the sets used.

\textit{Parallel calibration (second stage).}
For $T$ threads, the constants of the sequential stage are kept and four parallel constants are measured on top of them:
\begin{equation}
\label{eq:par_model}
\begin{split}
\hat{t}_T &= c_0 + p_0 + s\,(c_m m + c_{\text{NNZ}} \text{NNZ} + c_{\text{L1}} M_{\text{L1}}) + p_{\text{L2}} M_{\text{L2}} \\
&\quad + p_{\text{L3}} M^{\text{re}}_{\text{L3}} + T\,p^{T}_{\text{bw}} M^{\text{in}}_{\text{L3}}
\end{split}
\end{equation}
where $m$, NNZ and the miss counts belong to the bottleneck thread or CCX (\S\ref{sec:parallel}). The four new constants have simple meanings. $p_0$ is the fork, join and barrier cost of one call. $s$ scales a thread's own compute and L1-miss cost at the sequential constants, $w = c_m m + c_{\text{NNZ}}\,\text{NNZ} + c_{\text{L1}} M_{\text{L1}}$, because a thread runs slower when its neighbors are active. The L1 miss cost of $c_{\text{L1}}$ carries over to the parallel case because it is served by the core's private L2, which no other core uses. The cost of L2 and L3 misses change for the parallel case because they are served by the shared L3 and by memory, which all threads contend for: $p_{\text{L2}}$ is the cost of an L2 miss served by the shared L3 under contention, and $p_{\text{L3}}$ the cost of an L3 re-read under memory contention. The in-order L3 lines are streamed by the prefetcher, so they are limited by bandwidth rather than latency, as in the sequential model; they are set at $p^{T}_{\text{bw}}$, the time to transfer one 64-byte line at the memory bandwidth that STREAM measures with $T$ threads. Memory bandwidth is shared by all threads, so this cost applies to the machine's total in-order traffic, which is $T$ times the bottleneck thread's share; hence the factor $T$.

A parallel calibration set is four random matrices, one per regime of a thread's share of the data. Matrix A fits in L1. Matrix B fits in L2 but not L1. Its columns are drawn near the diagonal rather than uniformly, so that each thread's part of $x$ fits its L2 and B has no L2 misses; otherwise its time would contain $p_{\text{L2}}$, which is still unknown when $p_0$ and $s$ are solved. Matrix C fits in L3 but not L2. Matrix D does not fit in L3, even with the L2s added. The set is solved by back-substitution. A and B give $p_0$ and $s$, two equations in two unknowns. C then gives $p_{\text{L2}}$ from its L2 misses. D gives $p_{\text{L3}}$ from its re-reads, after its in-order cost is removed; A, B and C are solved without the in-order term, since their input vector stays resident across the CG iterations. As in the sequential stage, a set is used only if all four constants are positive. The model's constants are the per-coefficient median over the sets used. Because every constant is measured from SpMV itself rather than from a latency microbenchmark, it is an effective cost: it already includes the overlap of misses that are in flight at the same time and, at L1 and L2, the work of the hardware prefetcher.

\textit{A worked example.}
In the parallel calibration set of the same order ($T = 35$), matrices A and B run in 17.45 and 34.68\,$\mu$s, and their compute and L1-miss cost at the sequential constants is $w_A = 0.76$ and $w_B = 12.44$\,$\mu$s, so $s = (34.68 - 17.45)/(12.44 - 0.76) = 1.48$ and $p_0 = 17.45 - 0.38 - 1.48 \times 0.76 = 15.95$\,$\mu$s. Removing these known terms from C's time leaves 78.1\,$\mu$s for its 18{,}521 L2 misses, so $p_{\text{L2}} = 4.22$\,ns. Removing them, the in-order cost at $T p^{T}_{\text{bw}} = 38.0$\,ns per line, and the L2 misses at $p_{\text{L2}}$ from D's 37.42\,ms leaves 24.896\,ms for its 459{,}764 re-reads, so $p_{\text{L3}} = 54.1$\,ns.

\section{Evaluation of Prediction Accuracy}
\label{sec:evaluation}
In this section, we assess the accuracy of the analytical performance model and compare it with a state-of-the-art WISE \cite{yesil2023wise} sparsity-feature-based ML performance model and with the cache-simulation-based performance model of Trotter et al.~\cite{trotter2020cache}.

\subsection{Experimental Setup}
\label{sec:setup}

We evaluate on four machines from two vendors, covering three microarchitectures and a range of core counts and cache topologies.
Table~\ref{tab:machines} summarizes the hardware specifications.

\begin{table}[t]
\caption{Machine Specifications (cache sizes in binary units: KB $= 2^{10}$, MB $= 2^{20}$ bytes)}
\label{tab:machines}
\centering\footnotesize\setlength{\tabcolsep}{2pt}\renewcommand{\arraystretch}{1.0}
\begin{tabular*}{\columnwidth}{@{\extracolsep{\fill}}lcccc@{}}
\toprule
& \textbf{Intel-Server} & \textbf{Intel-Desktop} & \textbf{AMD-Desktop} & \textbf{AMD-Server} \\
\midrule
Processor & i9-10980XE & i7-11700KF & R7 3700X & EPYC 7452 \\
Arch & Cascade Lake & Rocket Lake & Zen\,2 & Zen\,2 \\
Cores & 18 & 8 & 8 & 32 \\
L1d (KB) & 32 & 48 & 32 & 32 \\
L2 (KB) & 1024 & 512 & 512 & 512 \\
L3 (MB) & 24.75 & 16 & 32 & 128 \\
CCXs & 1 & 1 & 2 & 8 \\
\multicolumn{5}{@{}l}{Stream (ns/line)} \\
\quad 1 thread & 4.36 & 1.99 & 2.33 & 2.24 \\
\quad $T$ threads & 1.08 & 1.83 & 2.41 & 0.56 \\
Memory (GB) & 128 & 64 & 32 & 128 \\
\bottomrule
\end{tabular*}
\end{table}


We time SpMV inside an actual Conjugate Gradient (CG) solver~\cite{asudeh2025effective} in CSR format, and the timer wraps only the SpMV step (\texttt{csr\_mv}) within each CG iteration. The reported runtime is thus of the kernel under realistic usage rather than in a repeated-execution benchmark loop, whose cache behavior can differ~\cite{asudeh2025effective}.
Reported runtime is the minimum over 10 timed CG iterations following 5 warm-up CG solves, with fixed CPU frequency and turbo disabled, following established benchmarking practice for reducing measurement bias and run-to-run variance~\cite{hoefler2015scientific,mytkowicz2009producing,treibig2010likwid}.
Hardware prefetchers and SMT are left on, and parallel runs use $T = 2\times\text{cores}-1$ threads; the remaining logical CPU carries no application thread, leaving room for OS and runtime activity. Threads are bound to cores (\texttt{OMP\_PLACES=cores}, \texttt{OMP\_PROC\_BIND=close}), which with the GNU OpenMP runtime places thread $t$ on core $t \bmod N_c$, with $N_c$ the number of cores, so every core but one runs two threads. All reported results are for parallel SpMV at $T$ threads, predicted by Eq.~\eqref{eq:par_model}.
The in-order cost $p_{\text{bw}}$ (\S\ref{sec:time_model}) is the time to transfer one 64-byte line at the STREAM triad bandwidth~\cite{mccalpin1995stream} measured in the same configuration at the run's thread count (with one thread for the sequential model, and with the $T$ threads of the parallel runs on the same cores for the parallel model), over arrays of at least 64M floats and counting the bytes actually moved (STREAM counts the written array once, but a write-allocate cache reads it in before writing it, so the bytes moved are $4/3$ of STREAM's count); it is the median of three runs of about a second each per thread count, repeatable within 4\% (Table~\ref{tab:machines}).

\textit{Datasets.}
The synthetic matrices are the random calibration sets of \S\ref{sec:calibset}, with sizes derived from each machine's cache sizes and timed on that machine at one thread and at $T$ threads (the sequential stage uses the one-thread timings, the parallel stage and WISE-DT the $T$-thread timings).
The same matrices are the baseline's training set and our model's measurement set, so we call their number the \emph{training count} for the baseline and the \emph{measurement count} for our model. The footprint $P$ of \S\ref{sec:streaming} is $8\,\text{NNZ} + 12\,m$ bytes with 4-byte values and indices.
The test set is SuiteSparse~\cite{davis2011university} symmetric matrices with $m \geq 5000$ (to avoid timing noise on very small matrices), giving 720 of the 1167 symmetric matrices.

\textit{Metric.}
To evaluate prediction accuracy, we use the Symmetric Absolute Percentage Error (SAPE)~\cite{makridakis1993accuracy} of each matrix $i$ and its mean over a set of $N$ matrices, the Symmetric Mean Absolute Percentage Error (SMAPE):
\begin{equation}
\label{eq:smape}
\text{SAPE}_i = \frac{200\,|t_i - \hat{t}_i|}{|t_i| + |\hat{t}_i|}\,\%, \quad \text{SMAPE} = \frac{1}{N} \sum_{i=1}^{N} \text{SAPE}_i
\end{equation}
where $t_i$ and $\hat{t}_i$ are the measured and predicted SpMV execution times. Both metrics are bounded between $0\%$ (perfect prediction) and $200\%$. We select SMAPE over the Mean Absolute Percentage Error (MAPE) because it is bounded, so matrices whose execution times span orders of magnitude (microseconds to hundreds of milliseconds) weigh equally and no single matrix dominates the mean, and symmetric, so over- and under-prediction are penalized equally, without MAPE's bias against over-estimates.

\textit{Matrix-count sweep.}
A question of interest is the number of matrices each method needs before its accuracy settles; so we give both methods the same growing pool of matrices and report accuracy at each count. The pool grows in whole calibration sets, because our model needs a complete set, three in-L1 matrices and one per cache regime, before it can produce constants at all. The smallest pool is one set of six matrices and the largest is 166 sets, 996 matrices. We write $N$ for the number of calibration matrices in the pool, six times the number of sets. The 166 sets are shuffled once and a pool takes its sets from the front of the shuffled list, so a larger pool contains every matrix of a smaller one and a change in accuracy comes from the added matrices alone. The shuffle is random, so we repeat it five times and report the median. WISE-DT trains on the same matrices, timed at $T$ threads. Unless stated, numbers are reported at $N = 48$ (eight calibration sets), the first point of the sweep at which the baseline has leveled off (Fig.~\ref{fig:main_results}, left), so that the comparison is fair to it. The analytical model itself does not need that many, since its curve is nearly flat from the first point (\S\ref{sec:par_results}, sample efficiency).

\subsection{Results}
\label{sec:par_results}
The analytical model's constants are measured only on the synthetic calibration sets, and every result below tests it on the 720 SuiteSparse matrices; no SuiteSparse matrix enters the measurement set.
We compare against a fitted baseline trained on the same calibration matrices: a decision-tree regressor on WISE's 65+ structural features, as in WISE~\cite{yesil2023wise} (WISE-DT). Our model has no regression stage.

\textit{WISE-DT protocol.}
WISE itself uses decision-tree classifiers for format selection~\cite{yesil2023wise}; we fit a decision-tree regressor on its features to the measured runtime. We tuned this baseline extensively. The target ($t$, $\log t$ or $\log(t/\text{NNZ})$), depth and pruning are chosen over WISE's own grid (depth $D \in \{5, 10, 15, 20\}$, cost-complexity pruning $\alpha \in \{0, 0.001, 0.005, 0.01, 0.05, 0.1\}$) per machine by cross-validation inside the training set (5-fold, and leave-one-out at $N = 6$, where the training set has only ten matrices, nine on AMD-Server). The settings are retained for each machine at every training count; each sweep point is a fresh fit on the matrices our model is calibrated on at that point, timed at $T$ threads.

\begin{figure}[t]
\centering
\begin{minipage}[t]{0.495\columnwidth}
\centering
\includegraphics[width=\linewidth]{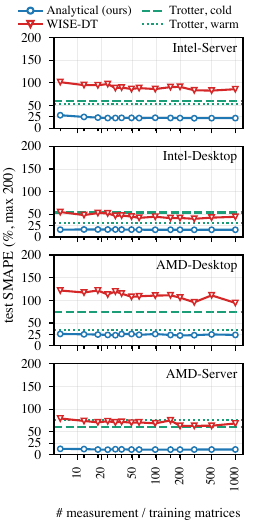}
\label{fig:sample_efficiency}
\end{minipage}\hfill
\begin{minipage}[t]{0.495\columnwidth}
\centering
\includegraphics[width=\linewidth]{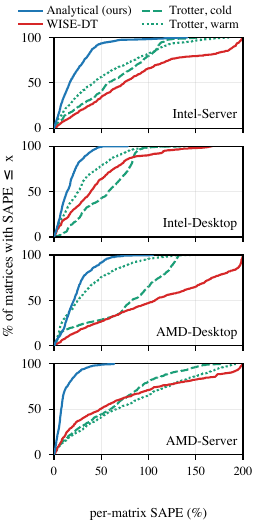}
\label{fig:cdf}
\end{minipage}
\caption{Results on 720 SuiteSparse matrices (symmetric, $m \geq 5000$); rows are machines. \textbf{(left)} Test SMAPE vs.\ the number of measurement matrices $N$ (analytical, blue~$\circ$; WISE-DT, red~$\triangledown$, trained on the same matrices), log axis, SMAPE axis 0--200, one marker per point of the sweep ($N = 6$ to $996$, whole calibration sets). \textbf{(right)} Per-matrix SAPE CDF at $N = 48$ (higher-and-to-the-left is better). Both methods use the same random calibration matrices. The model of Trotter et al.~\cite{trotter2020cache} (teal; dashed from a cold start, dotted with warm-up) uses no measurement matrices, so on the left it is a horizontal line.}
\Description{Two columns of plots for four machines, parallel runs. Left column: test error versus number of training matrices on a log axis, with the analytical model below the WISE model at every point, and two horizontal lines for the simulation-based model, above the analytical model on every machine. Right column: cumulative distributions of per-matrix error, with the analytical model's curve above and to the left of WISE, and the two curves of the simulation-based model.}
\label{fig:main_results}
\end{figure}

\textit{Accuracy comparison.}
The analytical model (Fig.~\ref{fig:main_results}, left, blue~$\circ$) predicts SuiteSparse runtimes with SMAPE of 11--26\%. WISE-DT, trained on the same random matrices, has much worse accuracy: at $N = 48$ (one random order) its median per-matrix SAPE is 39--107\%, against 8--21\% for the analytical model. Its SAPE CDF (Fig.~\ref{fig:main_results}, right, red) lies to the right of the analytical one on every machine, apart from at most three matrices below 1\% SAPE, and its sample-efficiency curve (Fig.~\ref{fig:main_results}, left, red~$\triangledown$) stays above the analytical curve on every machine at every point of the sweep, from $N = 6$ to $N = 996$.
Its inputs are miss counts computed against the target machine's actual cache geometry, plus $m$ and NNZ, so nothing in them encodes which family a matrix belongs to.

\textit{Sample efficiency.}
The analytical model's curve (Fig.~\ref{fig:main_results}, left, blue~$\circ$) is nearly flat from the first point. The measurement set is chosen to cover all cache regimes, so a single calibration set ($N = 6$) already gives SMAPE within 2.2 percentage points of the value at $N = 996$, except on Intel-Server; from two sets ($N = 12$) on, every point is within 2.6 points. On Intel-Server one of the five random orders has no usable first set (its $c_m$, from the sequential stage, comes out non-positive, as for 164 of the 830 sets at $N = 996$, which are not used), and its one-set point is 6.4 points high. WISE-DT (red~$\triangledown$) needs more data and levels off higher: its error drops over the first few dozen training matrices and then stays roughly level, and at $N = 996$ its SMAPE is still 2.8--6.2$\times$ that of the analytical model.

\textit{Signed-error analysis.}
SMAPE does not differentiate the direction of error. Hence Table~\ref{tab:bias} reports, per machine, the median of predicted over measured runtime $\hat{t}/t$ across the 720 test matrices. The analytical model is close to centered on every machine, with medians of 1.00--1.26; it over-predicts on the two desktops. WISE-DT is far from centered: it under-predicts on every machine, with medians of 0.32--0.84.

\begin{table}[t]
\caption{Median of predicted/measured runtime over the 720 test matrices, $N = 48$ (1.00 = centered; above 1 = over-prediction).}
\label{tab:bias}
\centering\tablestyle
\begin{tabular*}{\columnwidth}{@{\extracolsep{\fill}}lcccc@{}}
\toprule
& \textbf{Intel-Server} & \textbf{Intel-Desktop} & \textbf{AMD-Desktop} & \textbf{AMD-Server} \\
\midrule
Analytical & 1.02 & 1.09 & 1.26 & 1.00 \\
WISE-DT & 0.62 & 0.84 & 0.32 & 0.65 \\
\bottomrule
\end{tabular*}
\end{table}

\textit{Comparison with a simulation-based model.}
The closest prior analytical model is that of Trotter et al.~\cite{trotter2020cache}, which simulates every memory reference of the multithreaded SpMV through the cache hierarchy and bounds the time by the simulated traffic over measured bandwidths. We ran their simulator\footnote{\url{https://github.com/jamtrott/spmv-cache-trace}} and model for each of our machines, from a cold start and with the simulator's warm-up option, on the 720 test matrices (Table~\ref{tab:trotter}; teal in Fig.~\ref{fig:main_results}). The analytical model is more accurate on every machine, with SMAPE of 10.9--25.9\% against 53.9--74.4\% (30.8--75.3\% with warm-up), and its miss computation takes 0.14--0.18 core-hours for the dataset where their simulation takes 357--379. For the largest matrix alone, their simulation takes 52 hours and our miss computation 30--38 seconds, on one core of the same node type.

\begin{table}[t]
\caption{The simulation-based model of Trotter et al.~\cite{trotter2020cache}, from a cold start and with warm-up, and the analytical model ($N = 48$) on the 720 test matrices: SMAPE, median of predicted/measured runtime, and single-core time of the simulation or miss computation over the matrices (analytical: on a different node type).}
\label{tab:trotter}
\centering\tablestyle
\begin{tabular*}{\columnwidth}{@{\extracolsep{\fill}}lcccc@{}}
\toprule
& \textbf{Intel-Server} & \textbf{Intel-Desktop} & \textbf{AMD-Desktop} & \textbf{AMD-Server} \\
\midrule
\multicolumn{5}{@{}l}{SMAPE (\%)} \\
\quad \cite{trotter2020cache}, cold & 60.9 & 53.9 & 74.4 & 61.3 \\
\quad \cite{trotter2020cache}, warm & 52.9 & 30.8 & 33.8 & 75.3 \\
\quad Analytical & 22.7 & 16.2 & 25.9 & 10.9 \\
\multicolumn{5}{@{}l}{Median $\hat{t}/t$} \\
\quad \cite{trotter2020cache}, cold & 1.71 & 1.81 & 2.41 & 0.95 \\
\quad \cite{trotter2020cache}, warm & 0.91 & 1.03 & 0.87 & 0.63 \\
\quad Analytical & 1.02 & 1.09 & 1.26 & 1.00 \\
\multicolumn{5}{@{}l}{Analysis time (core-hours)} \\
\quad \cite{trotter2020cache}, cold & 362 & 359 & 357 & 358 \\
\quad \cite{trotter2020cache}, warm & 379 & 368 & 367 & 369 \\
\quad Analytical & 0.16 & 0.18 & 0.16 & 0.14 \\
\bottomrule
\end{tabular*}
\end{table}

\textit{Measured cost constants.}
\label{sec:constants}
An L3 miss costs more cycles than an L2 miss, which costs more than an L1 miss, so constants that reflect cache behavior should get higher with deeper levels. They do on every machine. With the constants of two calibration sets ($N = 12$), $p_{\text{L3}}$ is 6.1--83.0$\times$ $p_{\text{L2}}$, and $p_{\text{L2}}$ is 1.3--21$\times$ $c_{\text{L1}}$, which the parallel model carries from the sequential stage. Nothing in the measurement imposes this ordering, since each constant comes from a different cache regime of matrices. $c_{\text{L1}}$ is 0.24--0.69\,ns on every machine. $p_{\text{L3}}$ is 30--74\,ns per re-read, 0.8--2.1$\times$ the in-order cost $T\,p^{T}_{\text{bw}}$ (27--38\,ns). TLB misses, modeled the same way at each machine's DTLB geometry with a per-page-walk cost, changed the parallel SMAPE by at most 0.01 points on any machine and were therefore left out of the model.

\section{Utility in Design-Space Exploration}
\label{sec:dse}

Design-space exploration asks how a workload would run on a machine that does not exist yet, for example one with a smaller or less associative cache. Vendors answer it with detailed simulation, to study design alternatives ``long before actually building them''~\cite{emer2002asim}. IBM's Mambo and AMD's gem5-based APU model are built for exactly this, machines and cache hierarchies that do not yet exist~\cite{bohrer2004mambo,amd2015gem5apu}. The cost is high. Cycle-accurate simulation runs four to five orders of magnitude slower than native execution~\cite{wunderlich2003smarts,sanchez2013zsim,li2022simnet}, and sweeping a 720-matrix dataset through a simulator for every candidate design would be extremely expensive. The common response is to simulate a small representative slice and project the rest. Statistical sampling recovers whole-benchmark CPI within ${\pm}3\%$~\cite{wunderlich2003smarts}, and Intel reports using sample-and-project in production for ``predicting performance of those applications on future Itanium processors''~\cite{patil2004pinpoints}. Our model applies the same principle one level up, at the granularity of the matrix dataset. Its inputs are miss counts computed for a cache geometry, and its constants are costs of the machine, measured once from a dozen small synthetic matrices (\S\ref{sec:par_results}). A candidate design is then evaluated without measuring anything on it. The miss counts are recomputed for its geometry, the constants are kept, and a whole dataset is evaluated in seconds per matrix. If a design changes the costs themselves, a dozen matrices and a STREAM run through the simulator suffice to re-measure them, and the full dataset is still predicted analytically.

\textit{Design point.}
Since we do not have access to an accurate cycle-accurate simulator for any CPU architecture, we demonstrate the potential benefit of using the modeling approach in a design-space exploration context by using a feature on some Intel processors where a fraction of the ways of its set-associative cache can be turned off, thus enabling us to mimic a different architecture design point.

\begin{figure}[!t]
\centering
\includegraphics[width=0.99\linewidth]{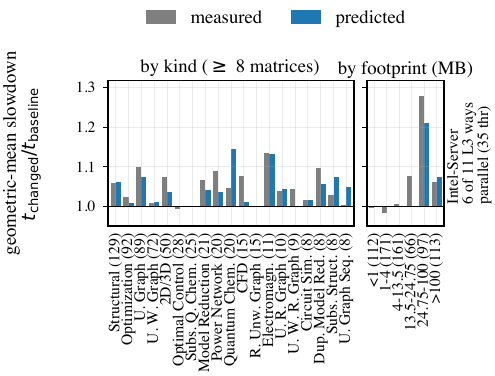}
\caption{Design-space exploration on Intel-Server with the L3 cut to 6 of 11 ways, in parallel with 35 threads, constants measured at $N = 12$: geometric-mean slowdown of each class of matrices under the changed design, measured (grey) and predicted from the baseline machine's constants (blue), by SuiteSparse \texttt{kind} with at least eight test matrices (left) and by footprint in MB $= 10^{6}$ bytes (right); the number of matrices in each class is in its label.}
\Description{Grouped bar charts comparing measured and predicted geometric-mean slowdown per matrix class in parallel runs on Intel-Server with the L3 cache reduced to 6 of 11 ways, by matrix kind (left) and by footprint (right).}
\label{fig:dse_cat}
\label{fig:dse}
\end{figure}

On Intel-Server we restrict the shared L3 to 6 of its 11 ways with Intel Cache Allocation Technology, from 24.75 to 13.5\,MB at the same 36,864 sets, and rerun the dataset. The model is given nothing from the reduced machine: the constants are those of the full machine, and the miss counts are recomputed by AARD and the streaming rule for the 6-way geometry. The change was run in parallel with 35 threads on all 720 test matrices, with the baseline constants measured at $N = 12$ (two calibration sets). We report the geometric mean of the slowdown $t_{\text{changed}}/t_{\text{baseline}}$ over each class of matrices, measured and predicted, for classes by SuiteSparse \texttt{kind} and by footprint (Fig.~\ref{fig:dse_cat}).

\textit{Cutting the L3.}
The measured slowdown is a footprint effect (Fig.~\ref{fig:dse_cat}, right), and the model correctly identifies where it occurs. With 35 threads on 18 cores the private L2s add 18\,MB to the 13.5\,MB L3 (\S\ref{sec:streaming}), so the 13.5--24.75\,MB matrices, which fit the full L3 but not the reduced one, slow down by $1.08\times$ (predicted $1.00\times$), while the 24.75--100\,MB class takes the hit, $1.28\times$ measured and $1.21\times$ predicted. The classes below 13.5\,MB measure $0.98$--$1.01\times$ where the model predicts no change, and the matrices above 100\,MB, whose CSR arrays stream from memory on both designs, slow down by $1.06\times$ ($1.07\times$ predicted) through the input-vector reuse the smaller L3 loses. By kind (Fig.~\ref{fig:dse_cat}, left) the electromagnetics problems had the greatest impact ($1.14\times$ measured, $1.13\times$ predicted); the model also predicts $1.15\times$ for the quantum-chemistry problems, which measure $1.05\times$, and is within $0.07$ of the measurement for every other kind.

\textit{Cost of the exploration.}
Predicting the effect of a candidate design costs the measurement set and a STREAM run per thread count on that design plus one linear evaluation per matrix. Few measurement matrices are needed for this. With the two calibration sets ($N = 12$) the SMAPE of the predicted slowdown over the 720 matrices is 6.0\% (6.0--6.3\% across the five random orders), the same as with $N = 996$.

Across all four machines, the model predicts parallel SuiteSparse runtimes from synthetic measurement matrices alone and transfers across matrix families with no in-family data; on Intel-Server it predicts which classes of matrices an architectural change will slow down, and by how much. Thus, assessment of the workload impact of many design points could be efficiently evaluated without having to perform expensive cycle-accurate simulations on the workload.

\section{Discussion}
\label{sec:discussion}
\subsection{Cost of the Model}
\label{sec:cost}
Evaluating a matrix with the model costs orders of magnitude less than simulating it. Cycle-accurate simulation runs $10^4$--$10^5\times$ slower than native execution~\cite{wunderlich2003smarts,sanchez2013zsim,li2022simnet}. The model's cost is the trace analysis, which parallelizes over cache sets, cache levels and the per-thread sub-traces (OpenMP, identical miss counts). Timed on the four machines of Table~\ref{tab:machines} over the 720 test matrices, computing a matrix's inputs for the parallel model takes a median of 64--99$\times$ one $T$-thread SpMV call on three machines and 413$\times$ on AMD-Server, whose 63-thread SpMV is the fastest of the four; the whole dataset takes 87--115\,s per machine. Against a single-thread SpMV call, the sequential model's inputs cost a median of 7--13$\times$. So a matrix is evaluated at $10^2$--$10^3\times$ its own execution time, two to three orders of magnitude below cycle-accurate simulation, and the model yields its execution time, which a cache simulation alone does not.

\subsection{Limitations and Future Work}
\label{sec:future}

\textit{Per-level separability.}
The miss counts are computed for each level on its own geometry from the same trace, as if every level saw the full access stream, and the cost of a miss is calibrated one level at a time, with the lower-level constants frozen before the next regime is solved. Real hierarchies are coupled: the L2 sees only the L1 misses, a victim L3 holds what the L2 evicted, and misses at different levels overlap in flight, so the cost of an L2 miss depends on the L3 traffic around it. The constants carry this coupling only as far as it was present in the regime each was measured in.


\textit{GPU SpMV modeling.}
GPU SpMV has a different memory model (high-bandwidth memory with warp-level coalescing, no traditional L1/L2/L3) and execution model (thousands of lanes per kernel launch, intra-warp divergence on irregular access), and we leave its analytical modeling to future work.

\section{Related Work}
\label{sec:related}

Classical reuse distance analysis~\cite{mattson1970evaluation, ding2003predicting} characterizes locality under a fully associative cache; its per-set form, Hill and Smith's all-associativity simulation~\cite{hill1989evaluating}, is equally classical, and AARD applies it to the coarsened input-vector trace of SpMV. Other set-associative models address programs whose access patterns are analyzable ahead of time: analytical and probabilistic cache models~\cite{agarwal1989analytical}, cache miss equations and polyhedral formulations for affine array code~\cite{ghosh1999cme,chatterjee2001exact,vera2004fast}, associativity corrections applied to stack distances under an assumption of uniform random set mapping~\cite{smith1978associativity,sen2013reuse}, and set-associative reuse-distance models for individual access patterns of GPU kernels and parameterized scientific codes~\cite{nugteren2014detailed,marin2004cross}. None of the latter applies to the data-dependent indirect access $x[\mathrm{col}[j]]$ of SpMV, whose set pressure follows the matrix's column structure.

Per-matrix cache simulation of SpMV exists, set-associative for one level~\cite{yzelman2009cache}, fully associative as classifier features~\cite{pogorelov2023performance} or for L2 misses~\cite{breiter2026sector}, and statistical models predict ensemble averages~\cite{temam1992characterizing,fraguela2003probabilistic}. To our knowledge, no prior work turns a given matrix's set-associative misses at all three levels into a predicted time with constants measured on the machine.

The roofline model~\cite{williams2009roofline} provides bandwidth-limited performance bounds as a function of measured operational intensity. The Execution-Cache-Memory (ECM) model~\cite{hager2016ecm} analytically models pipelined data transfers across cache levels for structured kernels but assumes regular access patterns, and does not model the cache behavior of irregular accesses like SpMV.

Among ML-based approaches to SpMV performance prediction and format selection, WISE~\cite{yesil2023wise} uses 65+ structural features (row/column distribution statistics, Gini coefficients, tile-based reuse metrics) with decision tree classifiers for SpMV format selection. 
In our experiments, WISE features generalize poorly when training on synthetic matrices and testing on real-world matrices.
Prior analytical treatments bound SpMV time with microbenchmarked latencies~\cite{vuduc2002bounds} or feed simulated traffic to a bandwidth-bound time model~\cite{trotter2020cache}; neither measures per-level costs from SpMV nor separates prefetched in-order traffic from re-reads. On our test matrices the latter is less accurate and far more expensive than our model (\S\ref{sec:par_results}).
Some methods predict a format rather than a runtime (classification rather than regression), on features that are order-invariant: row-distribution features for GPU format selection~\cite{sedaghati2015automatic,nisa2018effective}, cost-sensitive SVMs in BestSF~\cite{benatia2018bestsf}, and CNNs over the sparsity pattern treated as an image~\cite{zhao2018bridging}. Accuracy in the last of these is high within the training distribution, but the resulting model is neither interpretable nor hardware-aware.
SpChar~\cite{sgherzi2024spchar} combines hardware PMC features with structural features in decision tree regressors.

Most prior ML-based SpMV work trains and tests on the same dataset (typically SuiteSparse~\cite{davis2011university}), implicitly assuming that training and test distributions are similar.
Our work demonstrates that cross-family generalization---calibrating on designed synthetic matrices and testing on SuiteSparse---is achievable when the model directly captures the cache interaction rather than the sparsity structure alone.

Simulators such as gem5~\cite{binkert2011gem5} and Pin-based trace tools model cache behavior with high fidelity but are orders of magnitude slower than native execution, making them impractical for evaluating hundreds of matrices.
AARD computes its per-level miss counts in seconds per matrix.
Fed the same input-vector access stream, an LRU trace-driven cache simulator (Dinero~IV~\cite{edler1998dinero}) gives exactly AARD's miss counts at all three levels on all 720 test matrices, in the cache geometries of all four machines.
To produce the total miss counts, however, a simulator must replay every memory reference of the SpMV, not only the line-level input-vector stream AARD analyzes; with both tools run in one process over the dataset, simulating that full stream through the three-level hierarchy cost a median of 2.8--3.1$\times$ our miss computation per matrix (3.0--4.0$\times$ on the 322 matrices above one million nonzeros) and 2.1--2.7$\times$ over the 720 test matrices (0.40--0.45 vs.\ 0.17--0.19 core-hours).
Lightweight hardware-counter tools~\cite{treibig2010likwid} provide post-execution miss measurements, but only after running the kernel, so they cannot serve prediction.

\section{Conclusion}
\label{sec:conclusion}

This paper presents an analytical model for predicting SpMV execution time, with constants measured rather than fitted. A set-associative reuse-distance analysis of the matrix gives the L1, L2, and L3 miss counts, and together with the matrix dimensions they form a linear time model whose cost constants are measured on the machine, one cache regime at a time,
in sequential and in parallel. With constants measured on designed synthetic random matrices only, the model predicts parallel SpMV on 720 SuiteSparse matrices on four Intel and AMD machines with 2.8--6.4$\times$ lower error than a structural-feature model trained on the same matrices. It is also more accurate than the simulation-based model of Trotter et al.~\cite{trotter2020cache}, at a far lower analysis cost.


Structural-feature models like WISE, trained on the same matrices, lose most of their accuracy when the test matrices come from another family; our analytical model transfers, and its measurement set is small: two calibration sets ($N = 12$) come within 2.6 percentage points of the accuracy reached at $N = 996$.

\textit{Hardware design-space exploration.}
With the constants of the baseline machine and miss counts computed for the changed cache geometry, the model predicts which classes of matrices slow down under an L3 cut to 6 of 11 ways, and by how much, without running them on the changed machine. A candidate design in a simulator would need only the dozen measurement matrices and a STREAM run simulated, at one thread and at $T$ threads; the dataset is then predicted analytically.

\textit{Acknowledgment}: We acknowledge help from AI (Gemini, Claude) for coding as well as in improving the writing.

\bibliographystyle{IEEEtran}
\bibliography{refs}

\end{document}